\documentclass[pdflatex,sn-mathphys-num,iicol]{sn-jnl}% Math and Physical Sciences Numbered Reference Style
\usepackage{graphicx}%
\usepackage{multirow}%
\usepackage{amsmath,amssymb,amsfonts}%
\usepackage{amsthm}%
\usepackage{mathrsfs}%
\usepackage[title]{appendix}%
\usepackage{xcolor}%
\usepackage{textcomp}%
\usepackage{manyfoot}%
\usepackage{booktabs}%
\usepackage{algorithm}%
\usepackage{algorithmicx}%
\usepackage{algpseudocode}%
\usepackage{listings}%
\newcommand{\tomega}{\tilde{\omega}}
\newcommand{\tphi}{\tilde{\phi}}
\newcommand{\pl}{\mathrm{p}}
\newcommand{\imp}{ \mathrm{imp} }

\newcommand{\md}{ \mathrm{d} }

\newcommand{\QCP}{ \mathrm{QCP} }
\newcommand{\crit}{\mathrm{crit}}
\newcommand{\Ll}{ \mathrm{L} }
\begin{document}

\title[Quantum phase transition in a two-band $s_\pm$ superconductor]{Quantum phase transition in a two-band $s_\pm$ superconductor with nonmagnetic impurities}


\author*[1]{\fnm{Vadim A.} \sur{Shestakov}}\email{v\_shestakov@iph.krasn.ru}
\author[1]{\fnm{Maxim M.} \sur{Korshunov}}%\email{iiauthor@gmail.com}

\affil*[1]{\orgname{Kirensky Institute of Physics, Federal Research Center KSC SB RAS}, \orgaddress{\city{Krasnoyarsk}, \postcode{660036}, \country{Russia}}}

\abstract{Eliashberg equations, expressions for the Grand thermodynamic potential and London's penetration depth in the limit of absolute zero temperature are derived for a two-band $s_\pm$ superconductor with nonmagnetic impurities. Similar to the case of finite temperatures, there is a set of parameters in the vicinity of the Born limit where non-unique solutions of the equations exist, with the choice between them being made based on a minimum energy principle. A phase diagram and a surface of the minimum energy are plotted. For the given set of parameters, the latter has a kink corresponding to the quantum phase transition between $s_\pm$ and $s_{++}$ states. Away from such a region, order parameter at $s_\pm \to s_{++}$ transition changes smoothly that corresponds to a crossover. During the transition, an inverse square of the London's penetration depth shows distinctive behaviour, in particular, it has a prominent minimum corresponding to a gapless superconductivity.}

\maketitle

\section{Introduction.}\label{txt:intro}
Unconventional superconductors are known for their unusual response to disorder. While for classical superconductors the so-called Anderson theorem is held, with their critical temperature $T_c$ remaining intact as concentration $n_{imp}$ or scattering potential of nonmagnetic impurities $v$ being increased, in superconductors with a sign-changing order parameter either drop of $T_c$ in a manner of the Abrikosov-Gor'kov theory, or stabilizing $T_c$ with constant value are possible~\cite{KorshunovUFN2016}. The latter case is associated with the transition from the sign-changing order parameter, e.~g. $s_\pm$ type, to a sign-preserving one of $s_{++}$ type~\cite{EfremovKorshunov2011}. A minimal model giving rise to $s_\pm$ type is a two-band model of iron-based superconductors with spin-fluctuation pairing, where the order parameter has one sign within one band and the opposite sign within another~\cite{SadovskiiReview2008, HirschfeldKorshunov2011}. During the transition to $s_{++}$ type with the same sign within both bands, the smallest order parameter changes its sign crossing the zero. Such a transition depends not only on an impurity scattering rate $\Gamma_a$ containing concentration and scattering potential of impurities, but also on temperature $T$~\cite{Koshelev2014, Silaev2017, ShestakovKorshunovSymmetry2018}. Besides, near $s_\pm \to s_{++}$ transition in the vicinity of the Born limit there are few solutions of Eliashberg equations on the order parameter~\cite{FTT2025}. Using the Grand thermodynamic potential $\Omega$, which also sometime called the Landau free energy, one can choose from all of these solutions those corresponding to the minimum of $\Omega$~\cite{Shestakov_Korshunov_SUST2025}. Moreover, from the behaviour of $\Omega$ near the transition $s_\pm \to s_{++}$, one can determine the type of the transition: at temperatures higher than $T_{\mathrm{CEP}}$, $\Omega$ is a smooth function of disorder, with the transition being a crossover, while at $T < T_{\mathrm{CEP}}$ the Grand thermodynamic potential has a kink which leads to a discontinuous jump in its first derivative (entropy) and divergence in the second derivative (specific heat), i.~e. the first order phase transition takes place~\cite{JETPL2025eng}. The temperature $T_{\mathrm{CEP}}$ depends on a generalized scattering cross-section $\sigma$ playing a role of an impurity scattering ``strength'', and has the maximum in the case of weak scattering impurity, i.~e. in the Born limit with $\sigma=0$. With $\sigma$ increasing, the temperature $T_{\mathrm{CEP}}$ decreases and may become a quantum critical point~\cite{JETPL2025eng}.

Here we consider the zero temperature case within the two-band model of iron-based superconductors with nonmagnetic impurity scattering treated within the approximation of non-crossing diagrams ($\mathcal{T}$-matrix). It is shown that at $T = 0$, there is not only isolated quantum critical point, but an entire line of the first order quantum transition in the space of parameters $(\Gamma_a, \sigma)$. For this purpose, calculations are performed for gap functions $\Delta_\alpha$, renormalized order parameter $\tphi_\alpha$, and frequency $\tomega_\alpha$ within the Eliashberg theory, and for the change in the Grand thermodynamic potential due to the superconducting transition, $\Delta\Omega = \Omega_{\mathrm{S}} - \Omega_{\mathrm{N}}$, as well as for the London's penetration depth $\lambda_\Ll$. From an experimental point of view, the definitive features of the penetration depth $\lambda_\Ll$ and gap function $\Delta_\alpha$ depending on the parameters $\Gamma_a$ and $\sigma$ may prove the presence of the quantum phase transition.

\section{Eliashberg equations, the Grand thermodynamic potential and the penetration depth at the zero temperature.} \label{subsection:Eliashberg.dirty.null.T}
In the limit of $T = 0$, summation over Matsubara frequencies $\omega_n = (2n+1)\pi T$, $n \in \mathbb{Z}$, is changed to integration over frequency $\omega$, which is imaginary (Matsubara frequency)~\cite{AGD}:
\begin{equation} \label{eq:null.T.limit}
	T\sum_{\omega_n = -\infty}^{\infty}f(\omega_n) \overset{T = 0}{\longrightarrow} \frac{1}{2\pi}\int_{-\infty}^{\infty}f(\omega)\mathrm{d}\omega.
\end{equation}
Applying such a transformation to Eliashberg equations~\cite{KorshunovUFN2016}, we obtain the following expressions.
\begin{eqnarray}
	\tomega_a(\omega) = \omega &+& \sum_{\beta = a,b}\Lambda_{a\beta}^\omega\int_{-\infty}^{\infty}K(\omega-\omega')\frac{\tomega_\beta(\omega')}{Q_\beta(\omega')}\md\omega' \nonumber\\
	&+& \frac{\Gamma_a}{2D(\omega)}\left[\sigma(1-\eta^2)^2\frac{\tomega_a(\omega)}{Q_a(\omega)}\right.\label{eq:Eliashberg.omega.null.T.dirty}\\
	&+& \left.(1-\sigma)\left(\eta^2\frac{N_a}{N_b}\frac{\tomega_a(\omega)}{Q_a(\omega)} + \frac{\tomega_b(\omega)}{Q_b(\omega)} \right)\right],\nonumber
\end{eqnarray}
\begin{eqnarray}
	\tphi_a(\omega) &=& \sum_{\beta = a,b}\Lambda_{a\beta}^\phi\int_{-\infty}^{\infty}K(\omega-\omega')\frac{\tphi_{\beta}(\omega')}{Q_\beta(\omega')}\md\omega' \nonumber	\\
	&+& \frac{\Gamma_a}{2D(\omega)}\left[\sigma(1-\eta^2)^2\frac{\tphi_{a}(\omega)}{Q_a(\omega)}\right.\label{eq:Eliashberg.phi.null.T.dirty}\\ &+& \left.(1-\sigma)\left(\eta^2\frac{N_a}{N_b}\frac{\tphi_{a}(\omega)}{Q_a(\omega)} + \frac{\tphi_{b}(\omega)}{Q_b(\omega)} \right)\right],\nonumber
\end{eqnarray}
where $\tomega_{\alpha}(\omega)$ and $\tphi_{\alpha}(\omega)$ are the Matsubara frequency and superconducting order parameter at the band $\alpha$ renormalized with the Cooper interaction and impurity scattering, $Q_\alpha(\omega) = \sqrt{\tomega_\alpha^2(\omega) + \tilde\phi_{\alpha}^2(\omega)}$, $N_\alpha$ is a normal state density of states of electrons at the Fermi level, $\Lambda^{\omega,\phi}_{\alpha\beta}$ are coupling constants, $K(\omega-\omega') = \int_0^{\infty}\frac{\nu B(\nu)\mathrm{d}\nu}{(\omega-\omega')^2 + \nu^2}$ is the integral kernel of equations~(\ref{eq:Eliashberg.omega.null.T.dirty}) and~(\ref{eq:Eliashberg.phi.null.T.dirty}) containing a bosonic spectral function $B(\nu)$ providing the superconducting coupling and depending on the real frequency $\nu$~\cite{KorshunovUFN2016}. $D(\omega)$ is defined as:
\begin{equation}\label{eq:D}
	D(\omega) = (1-\sigma)^2 + \sigma^2(1-\eta^2)^2 + \sigma(1-\sigma)\kappa(\omega),
\end{equation}
where
\begin{equation}\label{eq:kappa}
	\kappa(\omega) = \eta^2\frac{N_a^2+N_b^2}{N_aN_b} + 2\frac{\tomega_a(\omega)\tomega_b(\omega)+\tphi_{a}(\omega)\tphi_{b}(\omega)}{Q_a(\omega)Q_b(\omega)}.
\end{equation}
Here the equations for the band $a$ are presented. From them, equations for the second band $b$ can be easily obtained by interchanging band indices ($\lbrace a,b \rbrace \to \lbrace b,a \rbrace$). The gap function $\Delta_\alpha(\omega)$ is related to the order parameter $\tphi_\alpha(\omega) = Z_\alpha(\omega) \Delta_\alpha(\omega)$ through a renormalizing factor $Z_\alpha(\omega) = \tomega_\alpha(\omega) / \omega$.

The impurity scattering rate and generalized cross-section entering equations~(\ref{eq:Eliashberg.omega.null.T.dirty}) and~(\ref{eq:Eliashberg.phi.null.T.dirty}) are defined in the following manner:
\begin{equation} \label{eq:Gamma_a}
	\Gamma_a = \frac{2n_{\imp}\sigma}{\pi N_a} = 2n_{\imp}\pi N_b u^2(1-\sigma),
\end{equation}
\begin{equation} \label{eq:sigma}
	\sigma = \frac{\pi^2N_aN_bu^2}{1 + \pi^2N_aN_bu^2}.
\end{equation}
The latter represents the strength of the impurity scattering potential consisting of interband $u$ and intraband $v = \eta u$ parts.

Expressions for change in the Grand thermodynamic potential $\Delta\Omega$ at $T=0$ are obtained from the finite-temperature one~\cite{JETPL2025eng, JSNM2025, Shestakov_Korshunov_SUST2025} after taking the limit~(\ref{eq:null.T.limit}):
\begin{eqnarray}\label{eq:DeltaOmega.null.T}
	\Delta\Omega_0 &=& - \frac{1}{2}\sum_{\alpha = a,b} N_{\alpha}\int_{-\infty}^{\infty}\biggl[ \frac{\omega\tomega_\alpha(\omega)}{Q_\alpha(\omega)} + Q_\alpha(\omega) \biggr.\nonumber\\
	&-& \biggl. \left|\omega\right| - \left|\tomega_\alpha^{\mathrm{N}}(\omega)\right| \biggr]\mathrm{d}\omega \nonumber\\
	&+& \frac{N_a\Gamma_a}{4}\int_{-\infty}^{\infty}\left[ \frac{2\sigma(1-\eta^2)^2 + (1-\sigma)\kappa(\omega)}{D(\omega)} \right.\nonumber\\
	&-& \left. \frac{2\sigma(1-\eta^2)^2 (1-\sigma)\kappa_{\mathrm{N}}}{D_{\mathrm{N}}} \right]\mathrm{d}\omega \nonumber\\
	&-& \frac{N_a\Gamma_a}{4\sigma}\int_{-\infty}^{\infty}\ln{\left[D(\omega)/D_\mathrm{N}\right]}\mathrm{d}\omega,
\end{eqnarray}
where $D_{\mathrm{N}} = (1-\sigma)^2 + \sigma^2(1-\eta^2)^2 + \sigma(1-\sigma)\kappa_{\mathrm{N}}$, $\kappa_{\mathrm{N}} = \eta^2\frac{N_a^2 + N_b^2}{N_aN_b} + 2$. It should be noted that in the Born limit of weak impurity scattering ($\pi u N_\alpha \ll 1$, i.~e. $\sigma=0$) and in the unitary limit of strongly scattering impurities ($\pi u N_\alpha \gg 1$, i.~e. $\sigma=1$), the expression for $\Delta\Omega_0$ contains only the first term. 

The London's penetration depth $\lambda_\Ll$ for a multi-band superconductor at the zero temperature is obtained from the finite-temperature one~\cite{KorshunovUFN2016, ShestakovKorshunovSUST2021} by taking the limit~(\ref{eq:null.T.limit}):
\begin{equation} \label{eq:Londons.null.T}
	\frac{1}{\lambda_\Ll^2} = \frac{1}{2}\sum_{\alpha}\left( \frac{\omega_{\pl\alpha}}{c} \right)^2 \int_{-\infty}^{\infty}{ \frac{\tphi^2_{\alpha}(\omega)}{Q_\alpha^3(\omega)} \mathrm{d}\omega },
\end{equation}
where $\omega_{\pl\alpha}$ is the electronic plasma frequency for the band $\alpha$, $c$ is the speed of light in the vacuum. 

\begin{figure}
	\centering
	(a)\includegraphics[width=0.4\textwidth]{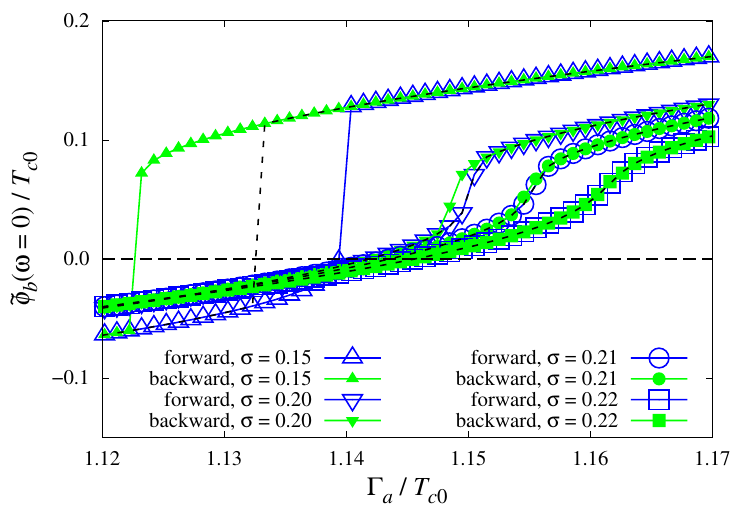}
	(b)\includegraphics[width=0.4\textwidth]{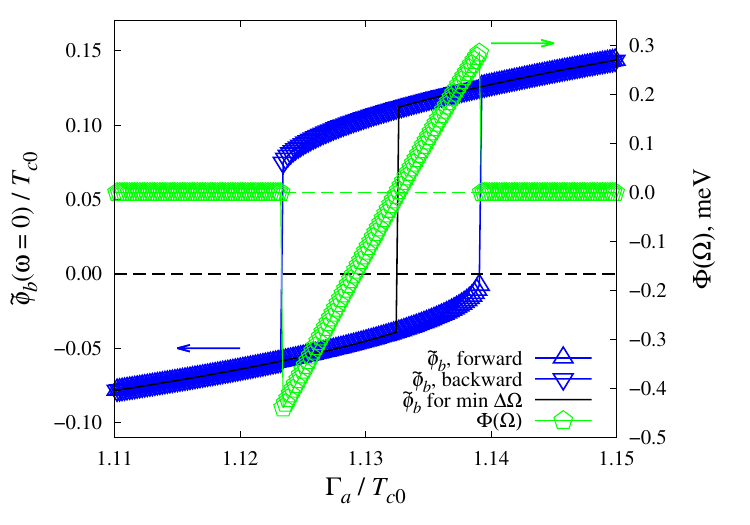}
	\caption{(a) The order parameter $\tphi_b(\omega=0,\Gamma_a)$ calculated from the Eliashberg equations with increasing (`forward') and decreasing (`backward') disorder via corresponding change in the impurity scattering rate $\Gamma_a$. Results are presented for $\sigma$ values located near the point where the type of the transition between $s_{\pm}$ and $s_{++}$ states is changed from the abrupt jump to the smooth crossover. The dashed curve represents the behaviour of $\tphi_{b}$ chosen according to the minimum of the energy. (b) The function $\Phi(\Omega)$~(\ref{eq:Big.Phi}) and order parameter $\tphi_b(\omega = 0)$ calculated for $\sigma = 0.15$. The black solid curve is for the energetically favourable solution.}
	\label{fig:hyst.phi}
\end{figure}

\section{Model parameters.} \label{section:Results.and.Discussion}
Results presented below are obtained for the following values of the coupling constants: $\lbrace \Lambda_{aa}, \Lambda_{ab}, \Lambda_{ba}, \Lambda_{bb} \rbrace = \lbrace 3.0, -0.2, -0.1, 0.5 \rbrace$. They are chosen so that an averaged over the band value $\langle \Lambda \rangle$ for the clean $s_{\pm}$ superconductor is positive, which is necessary for the transition $s_{\pm} \to s_{++}$ to occur~\cite{EfremovKorshunov2011}. With these constants, $T_{c0} = 40$~K in the clean case. Densities of states for the normal phase are chosen to be $N_a = 1.0656$~eV$^{-1}$ and $N_b = 2N_a$, with the total density of states $N = N_a + N_b$ being close to the one obtained from calculations within the density functional theory~\cite{Ferber2010, Yin2011, Sadovskii2012}. As in the previous works~\cite{JETPL2025eng, JSNM2025, Shestakov_Korshunov_SUST2025}, we assume the impurity scattering to take place in the interband channel only, i.e. $\eta = 0$. Plasma frequencies are chosen to be $\omega_{\pl a} = 2.34$~eV and $\omega_{\pl b} = 1.25$~eV, which are typical for iron pnictides and is consistent with those obtained from calculations within the density functional theory~\cite{Charnukha2011NatComm}. The generalized cross-section $\sigma$ takes values within the range of $[0.0, 1.0]$, excepting $\sigma = 0.5$ where at $T = 0$, $\omega = 0$ and $\eta = 0$ the denominator ~(\ref{eq:D}) vanishes leading to the divergence in the Eliashberg equations. The divergence comes from the divergence of series for $\mathcal{T}$-matrix at $\pi \sqrt{N_aN_b} u = 1$, since the pole emerging in $\mathcal{T}$-matrix due to an impurity bound state~\cite{Ohashi2002, Balatsky2006}. However, interesting problems of considering such a bound state or nonzero intraband scattering ($\eta \neq 0$) are out of scope of the current work.

\section{Hysteresis in solutions of Eliashberg equations and a minimum energy principle.} \label{subsection:Hysteresis}
\begin{figure}
	\centering
	\includegraphics[width=0.45\textwidth]{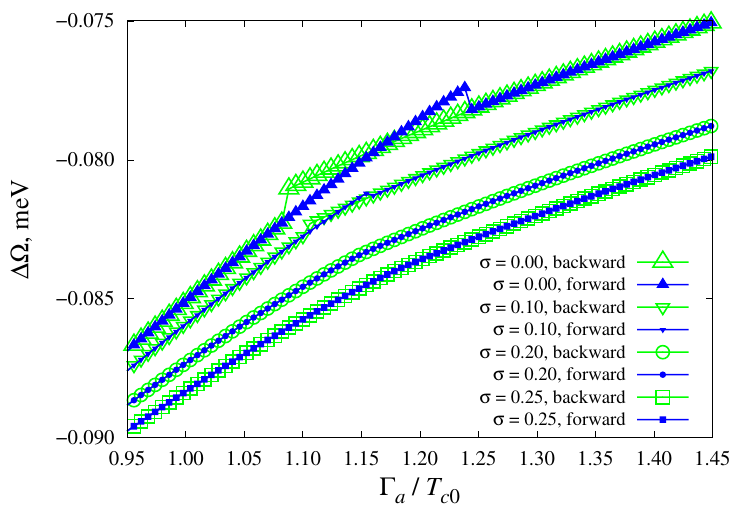}
	\caption{$\Delta\Omega_0$ for different values of $\sigma$. Hollow and filled markers correspond to the `backward' and `forward' solutions of the Eliashberg equations.}
	\label{fig:hyst.free.Energy}
\end{figure}
\begin{figure}
	\centering
	\includegraphics[width=0.45\textwidth]{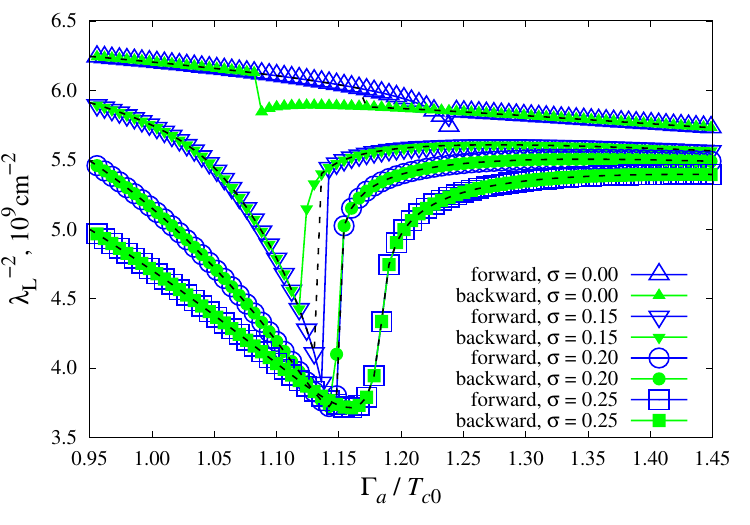}
	\caption{The inverse square of the penetration depth $\lambda_\Ll$ depending on $\Gamma_a$ plotted for different $\sigma$ values. $1/\lambda^2_\Ll$ is calculated from the solutions of the Eliashberg equations obtained for increasing (`forward') or decreasing (`backward') disorder. The black dashed line depicts $\lambda_\Ll^{-2}(\Gamma_a)$ corresponding to the minimum of energy $\Delta\Omega_0$.}
	\label{fig:hyst.inv.lambdaL2}
\end{figure}

Similar to the case of finite temperatures~\cite{JETPL2025eng, JSNM2025, Shestakov_Korshunov_SUST2025}, at $T = 0$ in the vicinity of the Born limit the Eliashberg equations can have two solutions depending on initial conditions. As ``seed'' values for self-consistent calculations of $\tomega_{\alpha}(\omega)$ and $\tphi_{\alpha}(\omega)$ from equations~(\ref{eq:Eliashberg.omega.null.T.dirty}) and~(\ref{eq:Eliashberg.phi.null.T.dirty}) at certain $\Gamma_a$, we choose  results obtained at previous step on $\Gamma_a$. The first solution is obtained from seed values for lesser $\Gamma_a$ (increasing disorder at each step is denoted with `forward'), the second one is obtained from seed values for greater $\Gamma_a$ (decreasing disorder at each step is denoted with `backward'). In  Fig.~\ref{fig:hyst.phi}(a) dependencies of $\tphi_b$ on $\Gamma_a$ obtained in such a way are plotted for different $\sigma$ values. For each solution we calculate $\Delta\Omega_0$, see. Fig.~\ref{fig:hyst.free.Energy}. In the Born limit ($\sigma=0$), a hysteresis is seen in $\Delta\Omega_0$ at $\Gamma_a$ in the range from 1.08 to 1.24~$T_{c0}$. With $\sigma$ increasing, $\Delta\Omega_0$ decreases, with the corresponding range of $\Gamma_a$ shrinking. At $\sigma \approx 0.2$, the hysteresis in Fig.~\ref{fig:hyst.free.Energy} is not seen already. However, it still persists, which is seen in the dependence of the London's penetration depth $\lambda_\Ll$ on $\Gamma_a$ plotted in Fig.~\ref{fig:hyst.inv.lambdaL2}. In the Born limit, dependency of $1/\lambda^2_\Ll$ on $\Gamma_a$ has a discontinuous jump corresponding to the transition between $s_{\pm}$ and $s_{++}$ states. Jump location depends on the direction of changing $\Gamma_a$, i.e. $1/\lambda^2_\Ll$ also has the hysteresis. Increasing $\sigma$ leads to decreasing the distance between jumps in the `forward' and `backward' directions; at $\sigma > 0.2$ the discontinuous jump is no more present, with ascent in $1/\lambda^2_\Ll$ being located at $\Gamma_a$ slightly to the right of the transition point. It should be noted, that although in Fig.~\ref{fig:hyst.free.Energy} at $\sigma = 0.25$ graphs for opposite directions of the disorder changing seem to be overlapping, values of $1/\lambda^2_\Ll$ for the `forward' and `backward' cases are not equal.

Let's introduce the difference of $\Delta\Omega_0$ for opposite directions of the disorder changing (F is for `forward' and B is for `backward'):
\begin{equation}\label{eq:Big.Phi}
	\Phi(\Omega) = \Delta\Omega_{0}^{F} - \Delta\Omega_{0}^{B} = \Omega_{\mathrm{S}}^{F} - \Omega_{\mathrm{S}}^{B}.
\end{equation}
Sign changing in this difference indicates the presence of the hysteresis in solutions of the Eliashberg equations, as it seen in Fig.~\ref{fig:hyst.phi}(b). In addition, if the sign of $\Phi(\Omega)$ is negative, the solution for the `forward' direction appears to be energetically favourable ($\Omega_{\mathrm{S}}^{F} < \Omega_{\mathrm{S}}^{B}$), while for positive $\Phi(\Omega)$ the `backward' solution is energetically favourable ($\Omega_{\mathrm{S}}^{B} < \Omega_{\mathrm{S}}^{F}$). If $\Phi(\Omega) = 0$, then either two different solutions become energetically degenerate, with the magnitude of $\tphi_\alpha$ changing abruptly, or the hysteresis is absent and there exists only the single solution. Therefore, the function $\Phi(\Omega)$ is a convenient tool for choosing solutions with the minimal energy.  Note that it depends on the Grand thermodynamic potential for the superconducting state only.

\begin{figure}
	\centering
	(a)\includegraphics[width=0.4\textwidth]{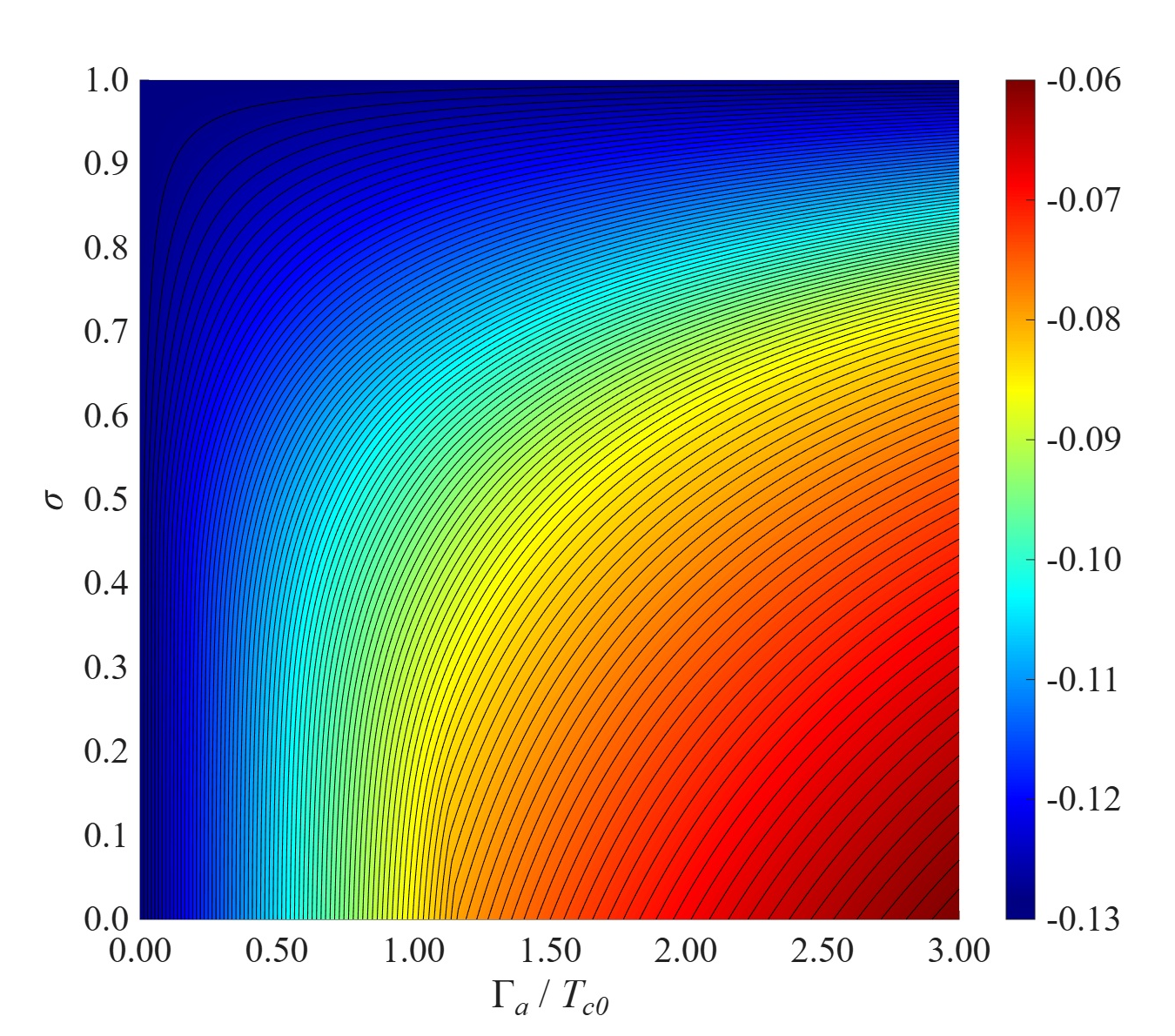}
	(b)\includegraphics[width=0.4\textwidth]{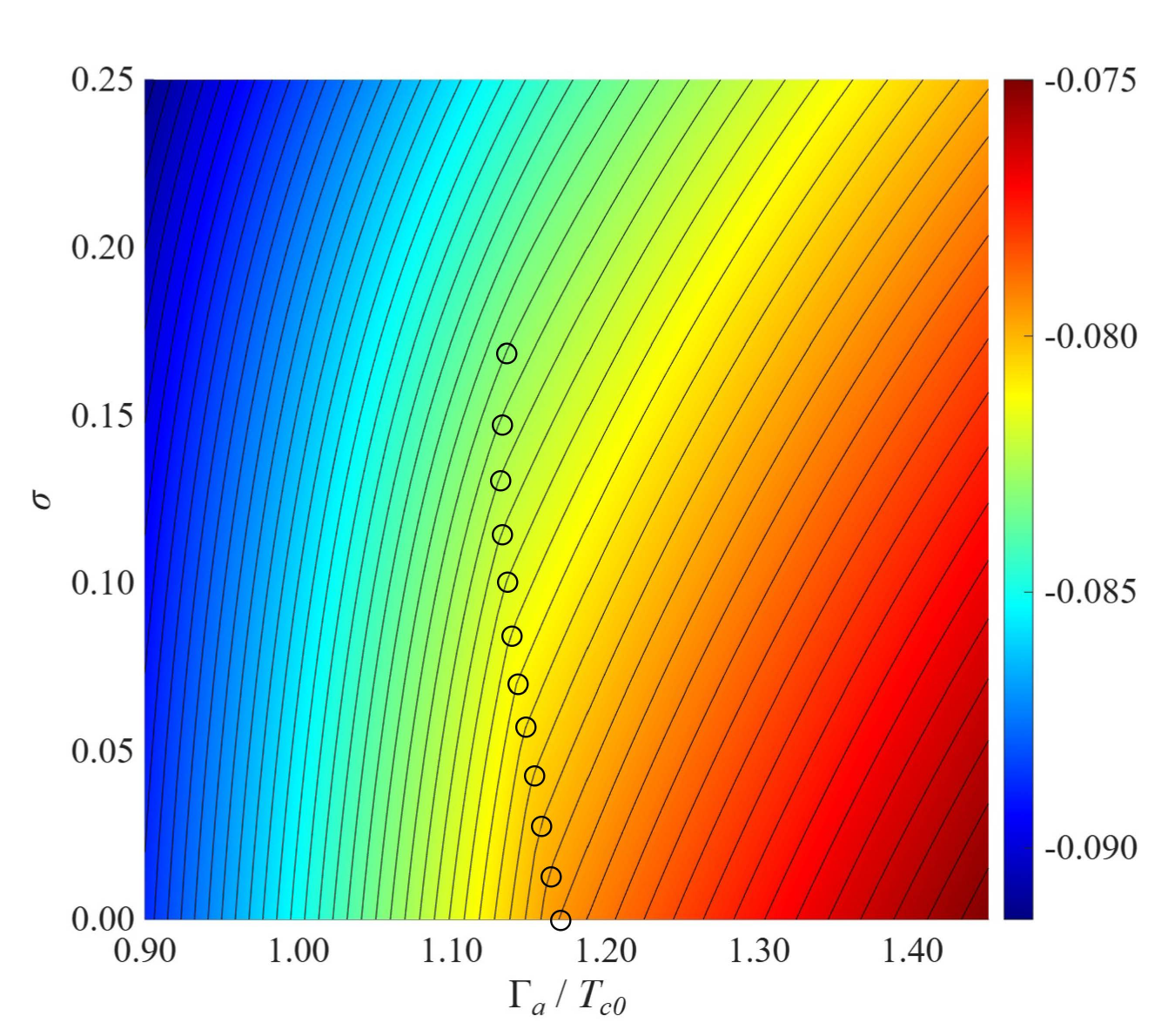}
	\caption{The surface of the minimum of the Grand thermodynamic potential $\Delta\Omega_0$ plotted in coordinates ($\Gamma_a, \sigma$). The generalized cross-section ranges from the Born limit ($\sigma = 0$) to the unitary one ($\sigma = 1$), with the impurity scattering rate being $0 \leq \Gamma_a \leq 3$~$T_{c0}$ (a). To make the kink line in $\Delta\Omega_0$ more prominent, contour lines are added. The panel (b) shows the area with the kink which location is denoted with circle markers.}
	\label{fig:surf.free.Energy}
\end{figure}

The surface of the minimum energy $\Delta\Omega_0(\Gamma_a, \sigma) = \min\left[\Delta\Omega_0^{F}(\Gamma_a,\sigma), \Delta\Omega_0^{B}(\Gamma_a,\sigma)\right]$, within axes ($\Gamma_a, \sigma$) is plotted in Fig.~\ref{fig:surf.free.Energy}(a) for the full range of $\sigma$ and for $\Gamma_a \in [0.00, 3.00] T_{c0}$, with Fig.~\ref{fig:surf.free.Energy}(b) demonstrating the surface for $\sigma \leq 0.25$ and $\Gamma_a \in (0.95, 1.45) T_{c0}$. $\Delta\Omega_0$ has the absolute minimum, first, in the clean limit, and, second, at $\sigma = 1$ as a consequence of the Anderson's theorem. In the area where two solutions of Eliashberg equations coexist, $\Delta\Omega_0$ has a kink which in Fig.~\ref{fig:surf.free.Energy}(b) is denoted with circle markers. It points out to the first order phase transition during the change of the order parameter structure from $s_{\pm}$ to $s_{++}$ one. Since we deal with the zero temperature, this transition is the quantum phase transition. Its line in coordinates ($\Gamma_a, \sigma$) corresponds to locations of the circle markers in Fig.~\ref{fig:surf.free.Energy}(b). Above this line, at $\sigma > 0.20$, the absence of the kink in $\Delta\Omega_0$ tells that the transition between $s_{\pm}$ and $s_{++}$ states becomes the smooth crossover.

\begin{figure}
	\centering
	(a)\includegraphics[width=0.4\textwidth]{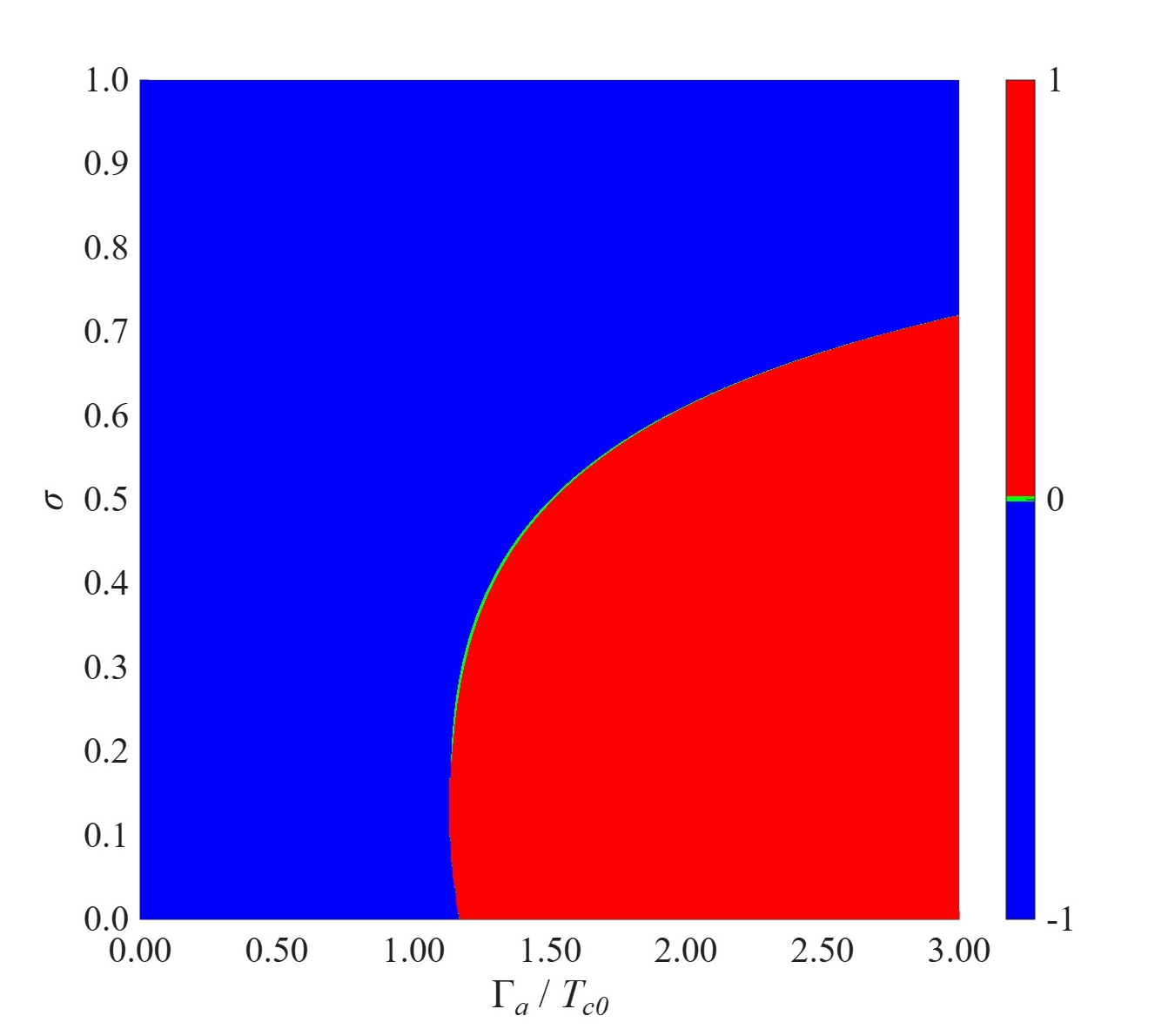}
	(b)\includegraphics[width=0.4\textwidth]{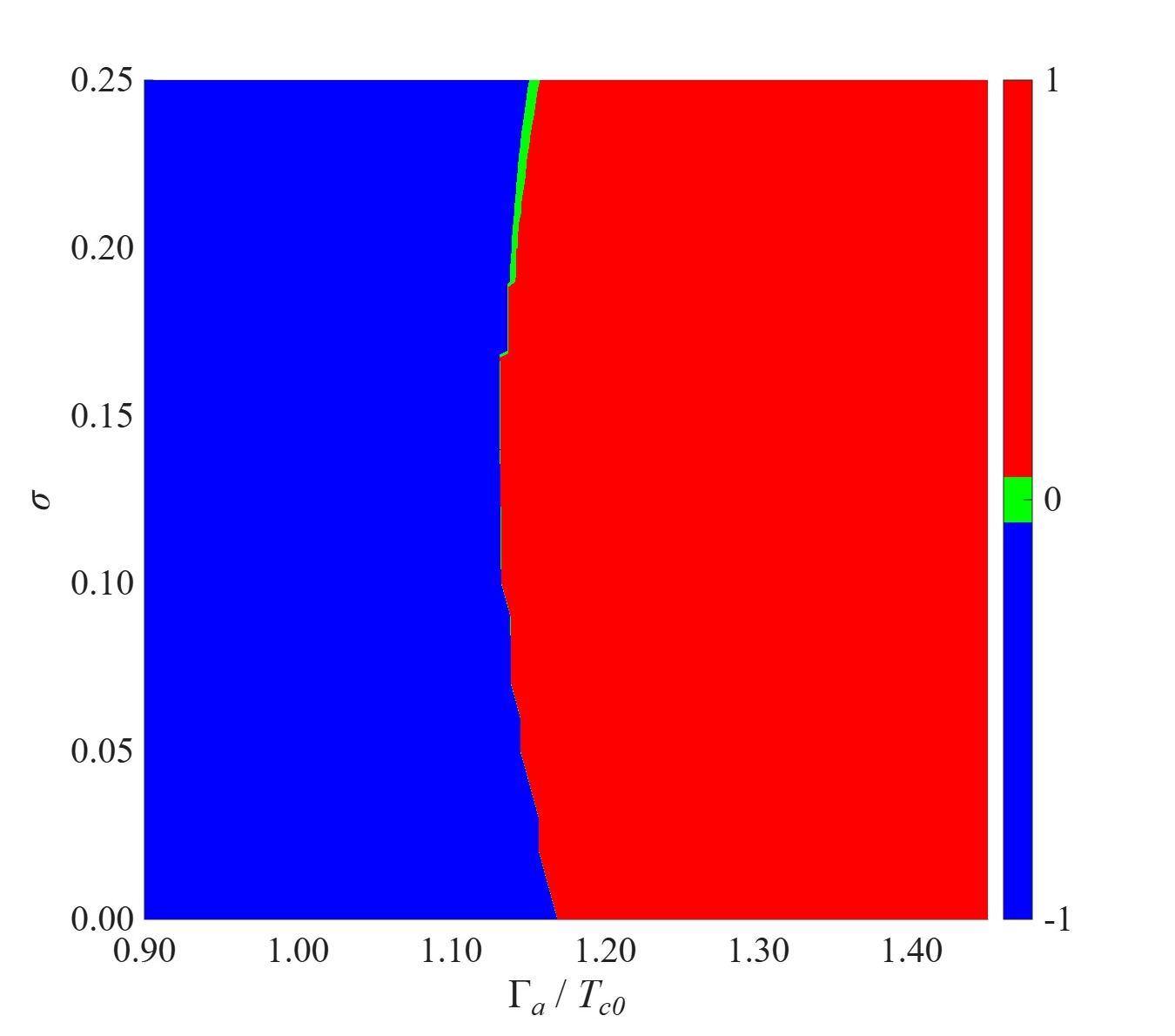}
	\caption{The phase diagram in coordinates ($\Gamma_a, \sigma$) representing the sign of the order parameter $\tphi_b$ within the band $b$ at $\omega = 0$. Blue colour denotes negative values of $\tphi_b$ corresponding to $s_{\pm}$ state, while red colour is for positive values, i.e. $s_{++}$ state. Green colour highlights close-to-zero $\tphi_{b}$ values; its presence tells that $\tphi_{b}$ smoothly passes through the zero, while its absence corresponding to the abrupt transition. Panel (b) shows the same area as shown in Fig.~\ref{fig:surf.free.Energy}(b).}
	\label{fig:surf.phi}
\end{figure}

Since we choose from solutions of the Eliashberg equations those corresponding to the minimum of energy, i.e. minimum of $\Delta\Omega_0$, change of the order parameter depending both on $\Gamma_a$ and $\sigma$ can be traced. Thus, we obtain a phase diagram representing the order parameter structure. Fig.~\ref{fig:surf.phi} shows the phase diagram representing the sign of $\tphi_b$ for $\omega = 0$ at different values of $\Gamma_a$ and $\sigma$. While the sign of the order parameter within the band $a$ does not depend on disorder, change of the sign $\tphi_{b}$ means the transition $s_{\pm} \to s_{++}$. Colour in the phase diagram is an indicator of the $\tphi_{b}$ sign: blue is for negative sign, and red is for positive one. The line separating $s_{\pm}$ and $s_{++}$ states has negative slope at low $\sigma$, i.~e. near the Born limit. This area is shown in Fig.~\ref{fig:surf.phi}(b) where green colour highlights the region of close-to-zero values of $\tphi_b$ to make vivid the two types of the transition between $s_{\pm}$ and $s_{++}$ states: the discontinuous jump and smooth change of the sign accompanying with passing through a gapless superconducting state~\cite{AGeng, AGD} with $\tphi_{b} = 0$.

\section{The penetration depth.} \label{subsection:Londons.Results}
\begin{figure}
	\centering
	(a)\includegraphics[width=0.40\textwidth]{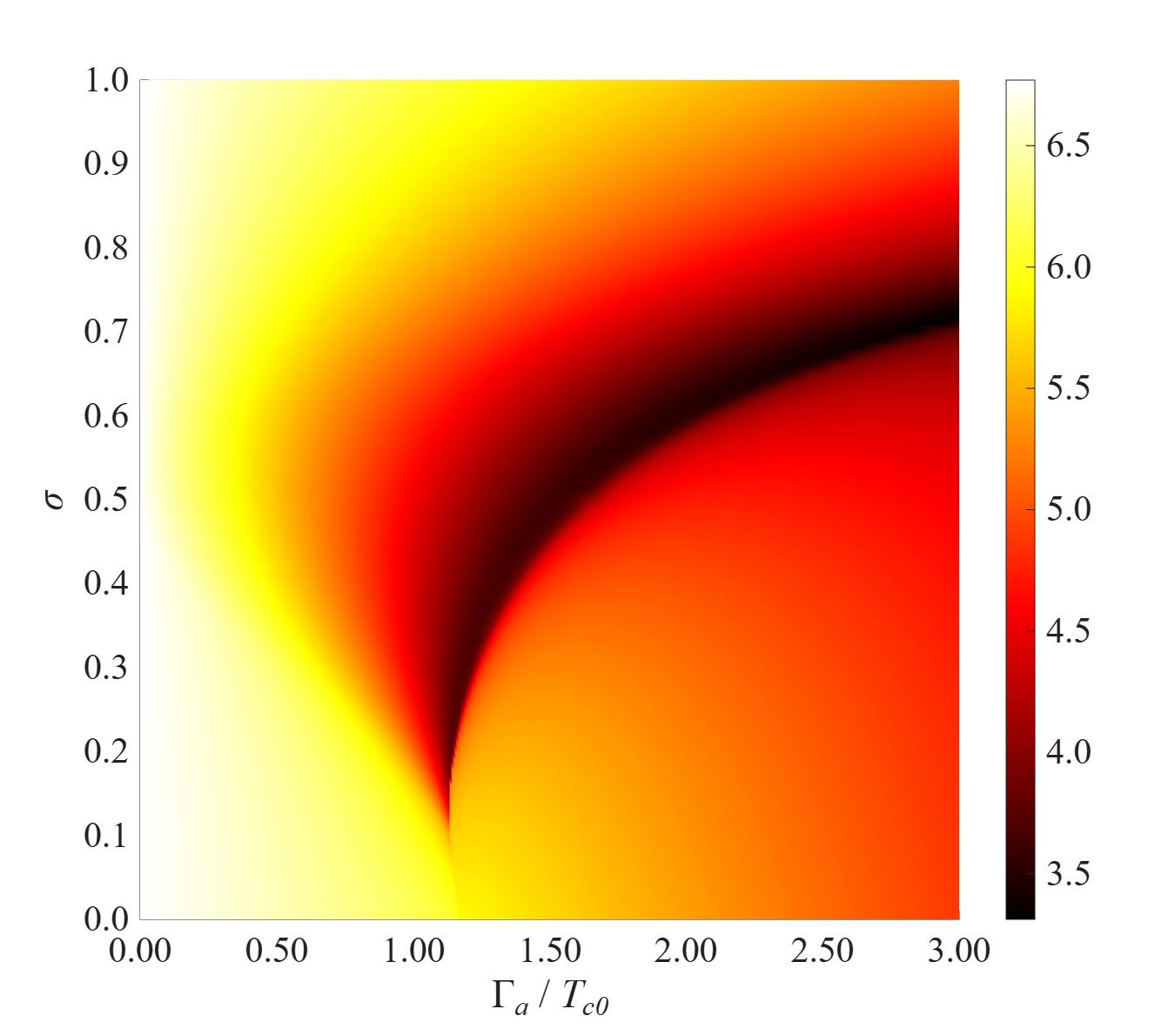}\\
	(b)\includegraphics[width=0.40\textwidth]{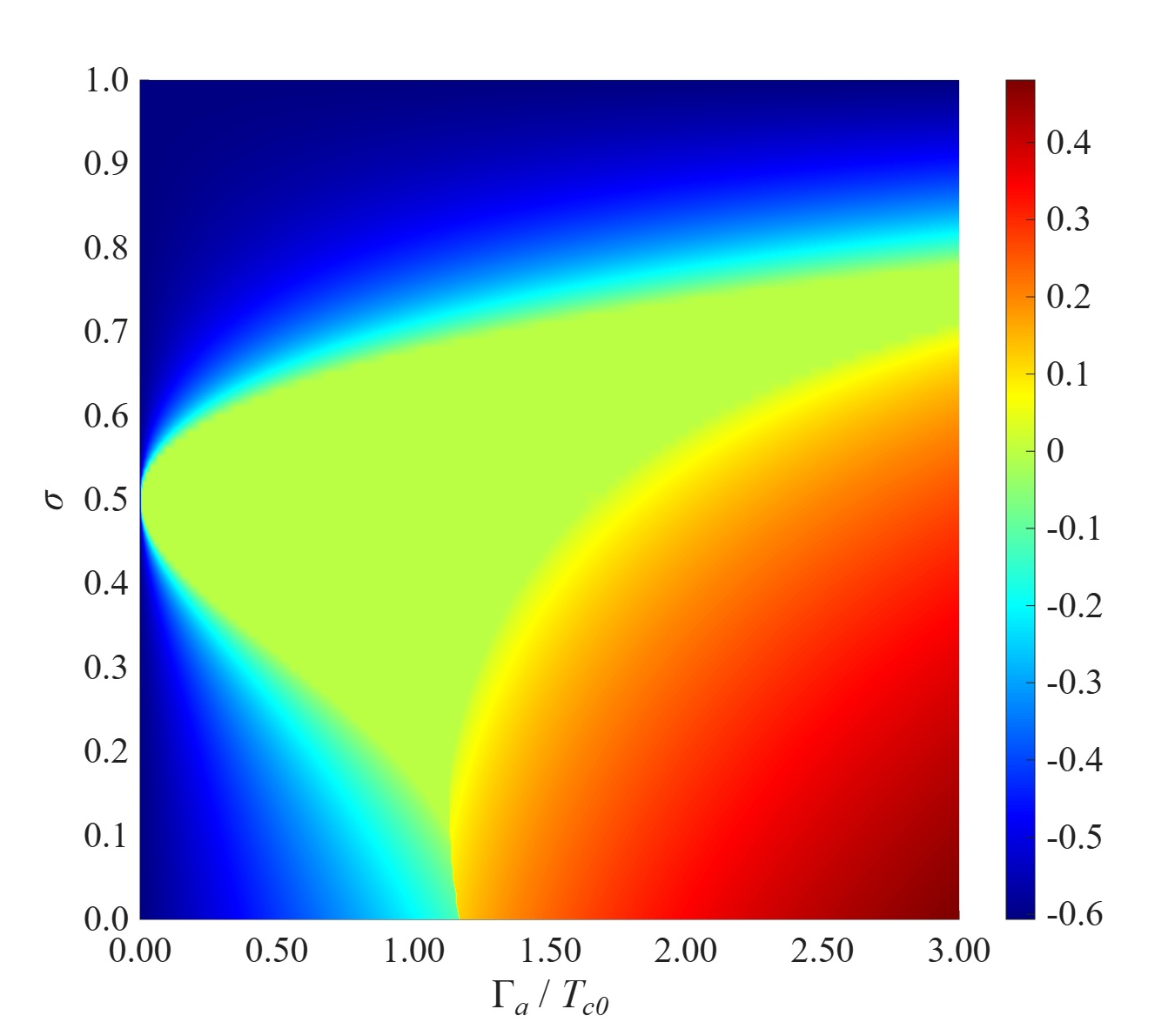}
	\caption{The London's penetration depth $1/\lambda^{2}_\Ll$ (a) and gap function $\Delta_b(\omega=3.5\cdot10^{-12}T_{c0})$ (b) corresponding to the minimum of $\Delta\Omega_0$ plotted in coordinates ($\Gamma_a, \sigma$). For $\Delta_b$, the colour palette changes from blue (for negative $\Delta_b$) to red (for positive $\Delta_b$) passing through green (close-to-zero $\Delta_b$). $\lambda^{-2}_\Ll$ is given in $10^9$cm$^{-2}$, while $\Delta_b$ is given in units of $T_{c0}$.} \label{fig:surf.Londons}
\end{figure}

The inverse square of the London's penetration depth corresponding to the minimum of energy is shown in Fig.~\ref{fig:surf.Londons}(a). This quantity demonstrates the same peculiarities as the order parameter has: discontinuous jump at $\sigma < 0.2$ and smooth behaviour at smooth change of sign of $\tphi_b$. The surface of $\lambda^{-2}_L(\Gamma_a, \sigma > 0.2)$ has a dip corresponding to the darkest area in Fig.~\ref{fig:surf.Londons}(a), with minima located in the vicinity of the transition points. Dark area near the dip corresponding to minimum values of $\lambda^{-2}_\Ll$ is the area where the superconductor becomes the gapless one (calculated values of the gap function are $\left|\Delta_b\right| \leq 10^{-9}$~$T_{c0}$), see. Fig.~\ref{fig:surf.Londons}(b). Besides, away from the smooth $s_{\pm} \to s_{++}$ transition, the order parameter $\tphi_b$ is finite, see. Fig.~\ref{fig:surf.phi}(b). The point is the smallness of $\Delta_b$ in such an area being compensated by the large value of the renormalizing factor $Z_b$.

\section{Critical end point and quantum critical point.} \label{subsection:CEP.QCP}
To determine the value of the impurity scattering rate $\Gamma_a^{\QCP}$ corresponding to the quantum critical point (QCP) where the transition changes its type from the discontinuous jump in $\tphi_b(\Gamma_a)$ to the smooth behaviour while passing through zero, let's introduce a `residual' order parameter:
\begin{equation} \label{eq:residual.phi}
	\delta\tphi_b(\Gamma_a^{\crit}) = \lim\limits_{\Gamma_a\to\Gamma_a^{\crit}+}\tphi_b(\Gamma_a) - 	\lim\limits_{\Gamma_a\to\Gamma_a^{\crit}-}\tphi_b(\Gamma_a).
\end{equation}
Here, $\Gamma_a^{\crit}$ is the impurity scattering rate at which the order parameter changes its sign, $\Gamma_a \to \Gamma_a^{\crit}+(-)$ means $\Gamma_a$ being infinitesimally close  to the right (left) of $\Gamma_a^{\crit}$. The residual order parameter is finite for the quantum phase transition, while it vanishes at the crossover. Thus, using equation~(\ref{eq:residual.phi}) we find the quantum critical point at the phase diagram Fig.~\ref{fig:surf.phi}(b): $\sigma^{\QCP} \approx 0.18$ and $\Gamma_a^{\QCP} \approx 1.139$~$T_{c0}$.

\begin{figure}
	\centering
	(a)\includegraphics[width=0.4\textwidth]{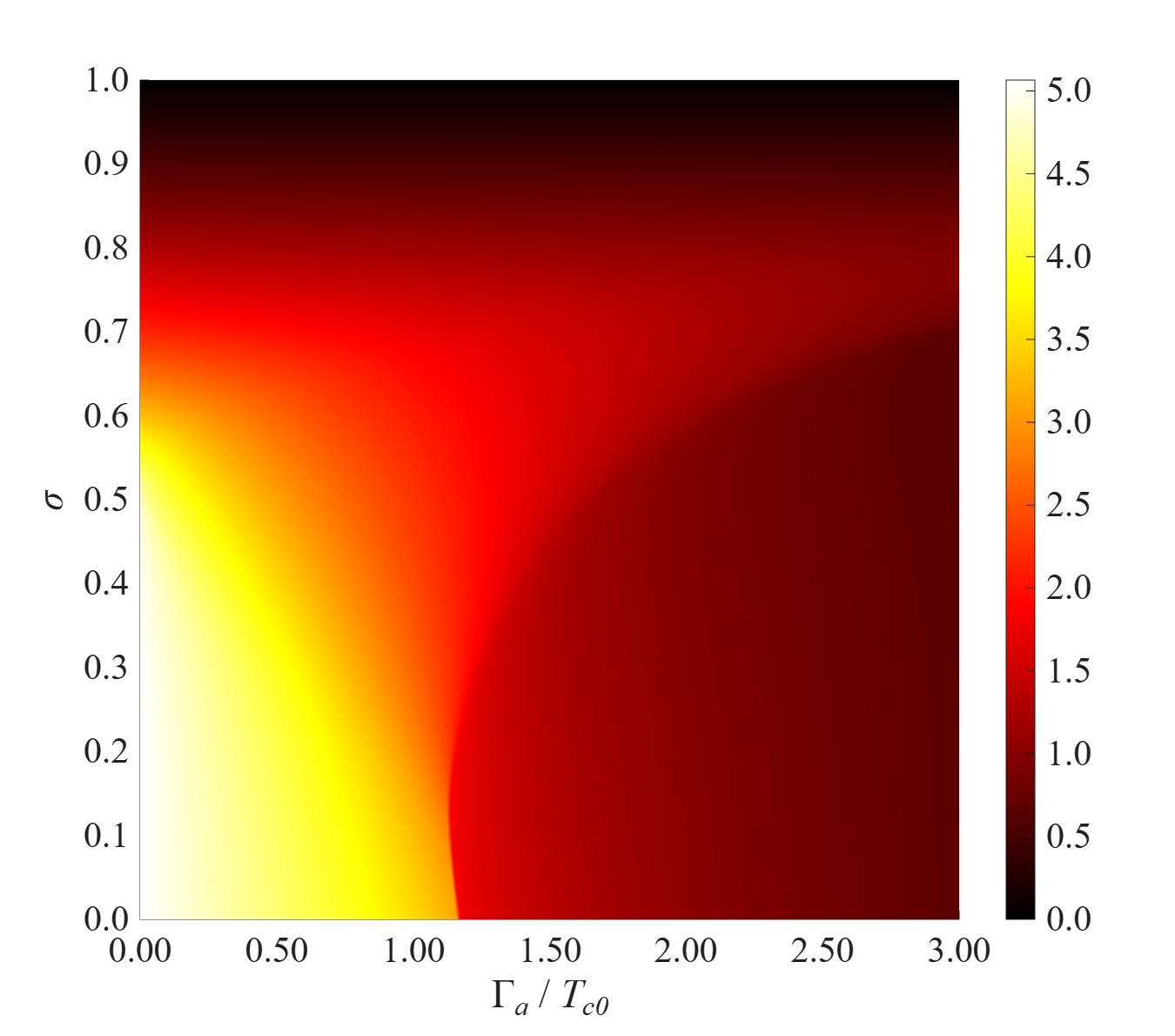}
	(b)\includegraphics[width=0.4\textwidth]{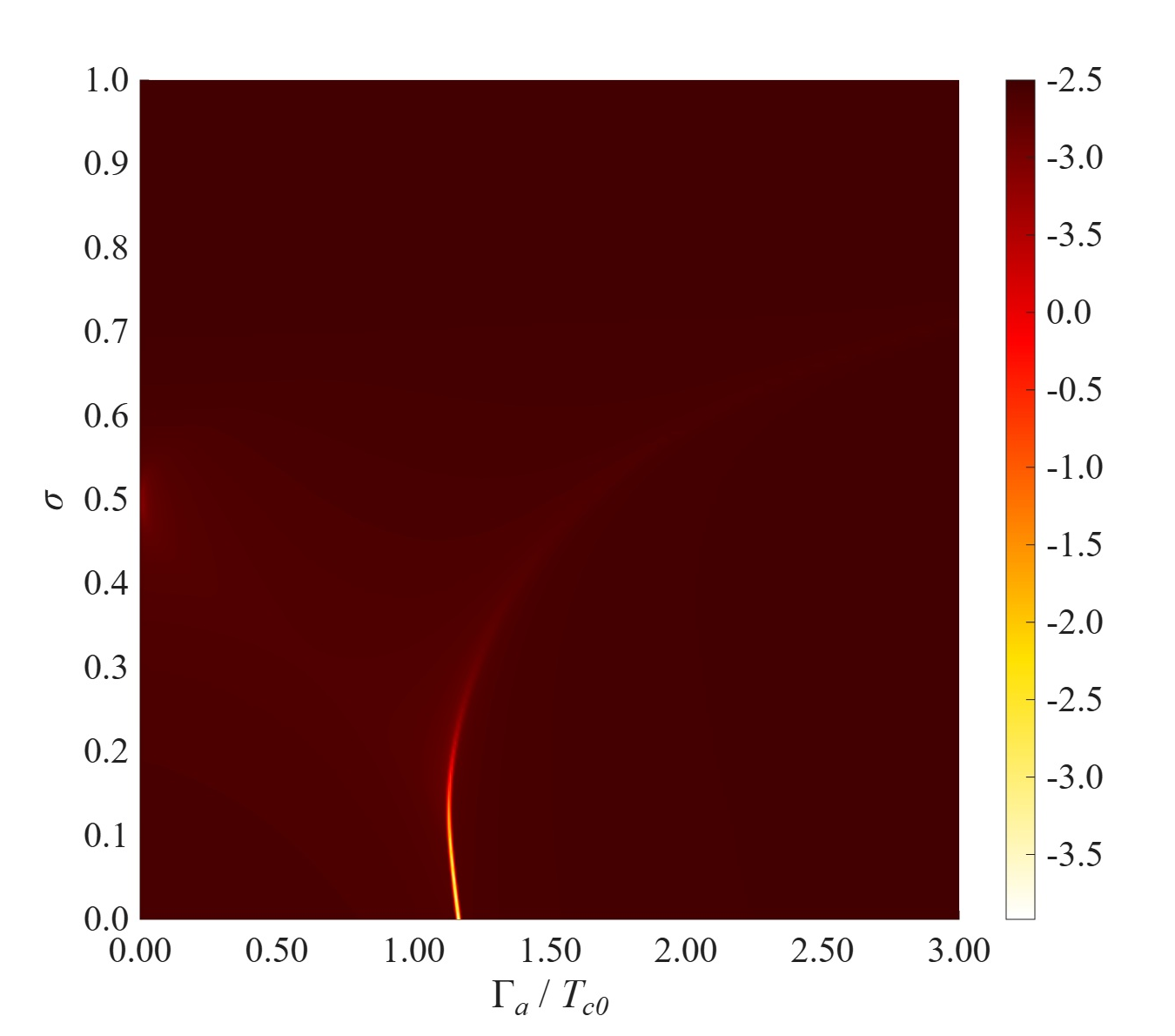}
	\caption{The first (a) and the second derivatives of $\Delta\Omega_0(\Gamma_a, \sigma)$ with respect to the parameter $\Gamma_a$. The kink in $\Delta\Omega_0$ at $\sigma \lesssim 0.2$ leads to discontinuous jump in the first derivative, and to divergence in the second one. Starting with $\sigma \approx 0.2$, there is a ``weak'' peculiarity corresponding to the flex point in $\tphi_b(\Gamma_a)$.}
	\label{fig:hyst.derivatives}
\end{figure}

Although the transition $s_\pm \to s_{++}$ becomes smooth at $\sigma > \sigma^{\QCP}$, the hysteresis in Eliashberg equations, jump in $\tphi_b$, and kink in $\Delta\Omega_0$ still persist at $\Gamma_a > \Gamma_a^{\QCP}$, see Fig.~\ref{fig:hyst.phi}(a). The kink in $\Delta\Omega_0$ arises when competition between different solutions is present, i.e. when the function $\Phi(\Omega)$ changes its sign. At $\sigma > 0.2$, change in sign of the $\Phi(\Omega)$ disappears, i.e. the competition between solutions disappears retaining only the `forward' solution. The jump in $\tphi_b$ also disappears, however there still remain a flex point in $\tphi_b(\Gamma_a)$. This leads to a peculiarity in the second derivative of the Grand thermodynamic potential with respect to $\Gamma_a$, i.e. in $\partial^2\Delta\Omega(\Gamma_a, \sigma) / \partial\Gamma_a^2$, while the first derivative $\partial\Delta\Omega(\Gamma_a, \sigma) / \partial\Gamma_a$ behaves smoothly. Surfaces of the first and second derivatives plotted in coordinates ($\Gamma_a, \sigma$) are shown in Fig.~\ref{fig:hyst.derivatives}(a) and (b), respectively. Thus, the quantity $\Phi(\Omega)$ is a good indicator of the presence of the first order phase transition below $\sigma^{\QCP}$ and the crossover above $\sigma^{\QCP}$, however, in the vicinity of the quantum phase transition the second derivative of the Grand thermodynamic potential with respect to the parameter $\Gamma_a$ appears to be more informative.

\section{Conclusions.}\label{txt:concl}
The Eliashberg equations are derived for a two-band $s_\pm$ superconductor with nonmagnetic impurities in the limit of absolute zero temperature for the Matsubara Green functions. Similar to the case of finite temperatures, at cross-section values $\sigma < 0.18$ there is the region of nonuniqueness (hysteresis) in solutions depending on the direction of the system evolution with respect to impurities $\Gamma_a$. Derivation is made for the expression for change in the Grand thermodynamic potential $\Delta\Omega_0$ at $T = 0$. The surface of the minimal energy is plotted. At the area where the hysteresis in solutions of the Eliashberg equations exists, $\Delta\Omega_0$ has the kink corresponding to the quantum phase transition between $s_\pm$ and $s_{++}$, i.e. the transition with respect to a parameter accompanying a peculiarity in the Grand thermodynamic potential at $T = 0$. At $\sigma > 0.18$, the order parameter structure changes smoothly which corresponds to the crossover. Change of the quantum phase transition to the crossover takes place at the quantum critical point with parameters: $\sigma^{QCP} \approx 0.18$, $\Gamma_a^{QCP} \approx 1.139 T_{c0}$. The inverse square of the London's penetration depth $\lambda_\Ll$ is calculated. In the space of parameters ($\Gamma_a, \sigma$), the quantity $1 / \lambda_\Ll^2$ has the prominent minimum corresponding to the gapless superconductivity with the gap function $\Delta_a = \Delta_b = 0$. The boundary of the gapless state in $\Delta\Omega_0$ is seen as the peculiarity in its second derivative with respect to $\Gamma_a$. The order parameter $\tilde\phi_b(\Gamma_a)$ reveals this peculiarity through the sharp-but-continuous change in its magnitude after the change its structure from $s_\pm$ to $s_{++}$ one.

\textbf{Acknowledgements.}\label{txt:ackn}
Authors thank A. O. Zlotnikov for helpful discussions.

\textbf{Funding.}\label{txt:fin}
The study was supported by the Russian Science Foundation grant N25-22-20043, \url{https://rscf.ru/project/25-22-20043/}, grant of the Krasnoyarsk Regional Science Foundation.

\textbf{Conflict of interests.} The authors declare no conflict of interest.

\end{document}